\documentclass[letterpaper]{article}

\usepackage[T1]{fontenc}
\usepackage{newpxtext,newpxmath}
\usepackage[margin=0.65in]{geometry}
\usepackage{setspace}
\usepackage{amsmath,graphicx,booktabs}
\usepackage[table]{xcolor}
\usepackage{float}
\usepackage{caption}
\newfloat{scheme}{htbp}{los}
\floatname{scheme}{Scheme}
\usepackage[superscript]{cite}
\makeatletter
\renewcommand{\maketitle}{%
  \par\begin{center}\LARGE\bfseries\@title\end{center}\par\medskip
}
\makeatother
\renewcommand{\author}[1]{{\large\itshape #1}}
\newenvironment{affiliations}{\par\medskip\begin{center}\normalsize}{\end{center}\par}
\usepackage[colorlinks=true, linkcolor=blue, citecolor=black, filecolor=magenta, urlcolor=blue]{hyperref}

\title{\textbf{Quantification of ionic losses in perovskite solar cells by experimentally determining the "ion-free" voltage}}
\date{}

\begin{document}
\maketitle
\begin{center}
\author{Miguel Torre Cachafeiro\textsuperscript{1,\dag},}
\author{Sharun P. Shaji\textsuperscript{1,2,\dag},}
\author{Huagui Lai\textsuperscript{1},}
\author{Fuxiang Ji\textsuperscript{1},}
\author{Matthias Diethelm\textsuperscript{3},}
\author{Wolfgang Tress\textsuperscript{1,4,*}}
\end{center}
\begin{affiliations}
\textsuperscript{1}Institute of Computational Physics, Zurich University of Applied Sciences (ZHAW), 8400 Winterthur, Switzerland\\
\textsuperscript{2}Department of Mathematical Modeling and Machine Learning, University of Zurich, 8006 Zurich, Switzerland\\
\textsuperscript{3}Fluxim AG, Katharina-Sulzer-Platz 2, 8400 Winterthur, Switzerland\\
\textsuperscript{4}Physik-Institut, University of Zurich, 8006 Zurich, Switzerland\\[4pt]
\textsuperscript{\dag}These authors contributed equally to this work.\\
\textsuperscript{*}Email: \texttt{wolfgang.tress@zhaw.ch}
\end{affiliations}

\begin{abstract}
Lead halide perovskites are mixed ionic–electronic conductors, and their mobile ions remain a critical concern for the development of commercial perovskite solar cells (PSCs). Ionic accumulation is often considered to play an important role when analyzing the source of power conversion efficiency (PCE) losses, either initially after fabrication or with degradation during operation, and device design modifications often target it. However, quantifying the ion-induced performance loss requires a method to approximate the PCE of the equivalent device without ions. Here it is shown how to identify the 'ion-free' voltage ($V_\mathrm{IF}$), i.e. the applied voltage at which the ion-induced change in the electrostatic potential is minimised, using transient ion current (TIC) measurements, commonly known as bias-assisted charge extraction (BACE). $V_\mathrm{IF}$ can be identified from the change in slope of the initial TIC signal as a function of preconditioning voltage, which marks the switch in polarity of the ionic accumulation, as demonstrated in drift-diffusion simulations. Equilibrating the device at $V_\mathrm{IF}$ and measuring fast before ions can respond provides an experimental route to quantify ionic PCE losses, or gains, relative to the condition at which the net ionic space charge is minimised. The analysis is used to evaluate the influence of thin interfacial layers, such as self-assembled monolayers (SAMs) and bathocuproine (BCP), on the built-in potential and $V_\mathrm{IF}$ of PSCs. These findings advance the understanding of electrostatics and ionic effects in PSCs and provide a simple method to experimentally quantify ion-dependent PCE changes.
\end{abstract}

%%% Main text:

Lead halide perovskite photovoltaic devices show promising power conversion efficiency (PCE), but understanding their stability and degradation modes remains a key challenge.\cite{silverman2025durability} Mobile ions in perovskite, which can migrate and screen the internal electric field, are widely considered to play a central role in PCE losses.\cite{thiesbrummel2026ion} Quantifying the ion-induced PCE loss in a perovskite solar cell (PSC) requires a reference measurement that approximates the performance of an equivalent device without ions.\cite{torre2025ionic} This primarily means preventing the screening effect of ions when measuring a current density--voltage ($J$--$V$) curve, but also ideally preconditioning the device such that the ionic space charge vanishes: anions and cations are evenly distributed throughout the perovskite bulk at equal density. Accordingly, we define here the ``ion-free'' voltage ($V_{\rm IF}$) as the applied voltage at which the net ionic charge reaches a minimum. In this letter, we use drift-diffusion (DD) simulations and experimental measurements to demonstrate how to identify the precondition voltage corresponding to $V_{\rm IF}$ and use it to quantify ionic PCE losses (or gains) in PSCs. 

\begin{figure}[h]
\centering
  \includegraphics[width=\textwidth]{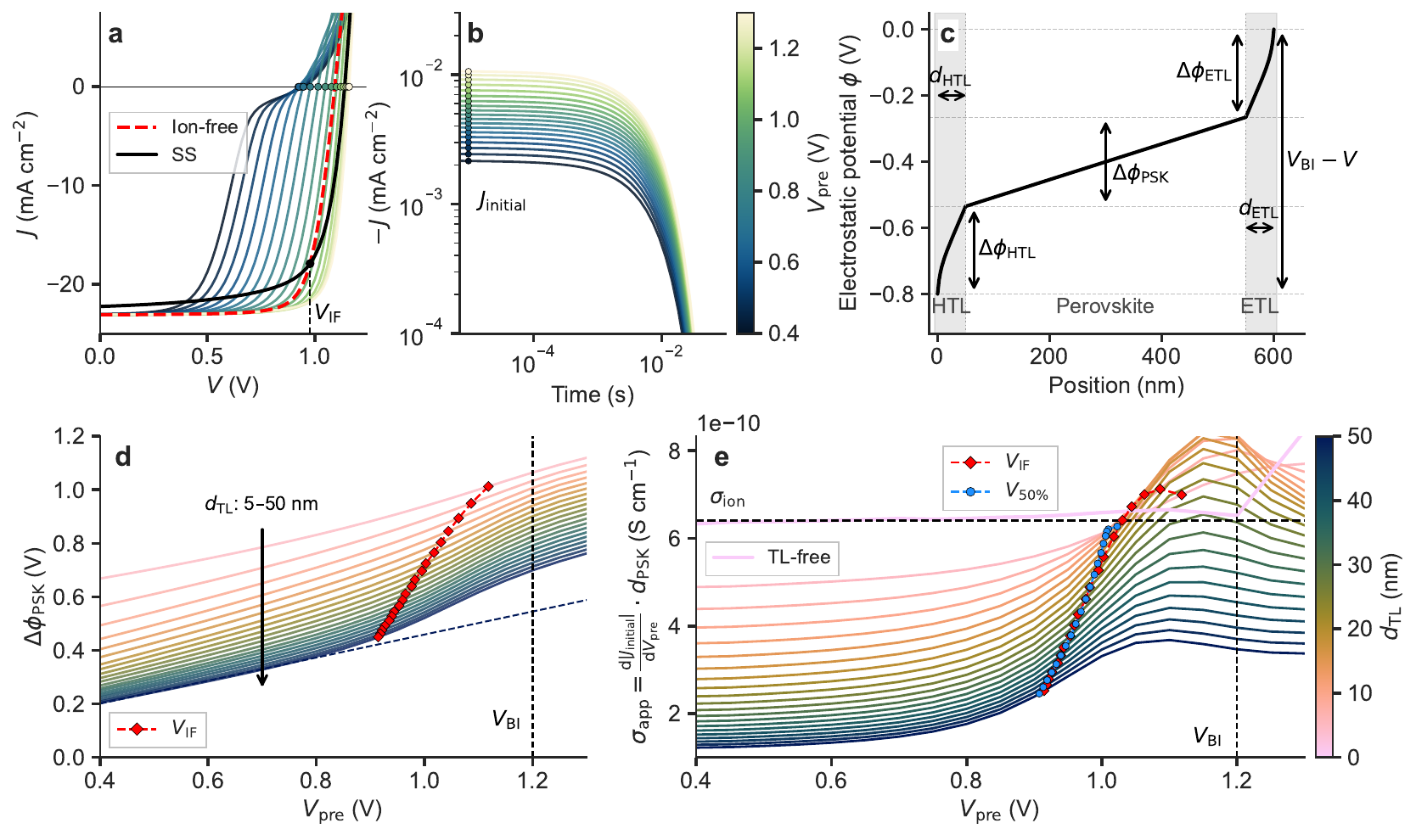}
  \caption{Simulated $J$--$V$ curves for a device with ions ($10^{17}$\,cm$^{-3}$) and interface recombination, for different ionic distributions ($V_{\mathrm{pre}}$), showing also the steady-state (SS) and ion-free $J$--$V$. (b) Simulated TIC for different $V_{\mathrm{pre}}$, highlighting the initial current $J_{\rm initial}$. (c) Schematic showing the potential partition across a PSC with TLs. (d) Simulated $\Delta\phi_{\rm PSK}$ at 0\,V for varied ionic distributions ($V_{\mathrm{pre}}$) and TL thicknesses ($d_{\rm TL}=d_{\rm ETL}=d_{\rm HTL}$), showing how the slope of $\Delta\phi_{\rm PSK}$ versus $V_{\rm pre}$ changes at $V_{\rm pre}=V_{\rm IF}$ (red markers), becoming steeper above it. $V_{\rm IF}$ is the $V_{\rm pre}$ at which the integrated absolute net ionic charge ($\int_0^{d_{\rm PSK}} |c(x)-a(x)|\,dx$) reaches a minimum. (e) Apparent ionic conductivity from Eq.\,\ref{eq:sigma_app}, showing $V_{\mathrm{IF}}$ and $V_{\mathrm{50\%}}$, the $V_{\mathrm{pre}}$ at which $\sigma_{\mathrm{app}}$ reaches half-maximum above its low-$V_{\mathrm{pre}}$ baseline.}
  \label{fig1}
\end{figure}

In PSCs, $V_{\rm IF}$ is not necessarily equal to the built-in voltage $V_{\rm BI}$, due to the electrostatic potential drop ($\Delta\phi_{\rm TL}$) across the charge transport layers (TLs). Nor is it equivalent to the illuminated open-circuit voltage $V_{\rm OC}$ applied in the dark, as often used in literature to approximate this condition.\cite{le2022quantification,diekmann2023determination,thiesbrummel2024ion,seid2025mitigating} Hart et al. analogously defined $V_{\rm IF}$ as the perovskite flat band condition $V_{\rm flat}$, i.e. the applied voltage at which the electric field in the perovskite vanishes and the ion distribution is most uniform.\cite{hart2024more} The method previously reported identifies $V_{\rm IF}$, or $V_{\rm flat}$, from pulsed $J$–$V$ curves by analysing their slope at open circuit, ${dJ}/{dV}|_{V_{\rm OC}}$, as a function of the preconditioning voltage $V_{\rm pre}$, which sets the ionic distribution.\cite{hill2023ionic,hart2024more} Fig.\,\ref{fig1}a shows simulated pulsed $J$–$V$ curves for different $V_{\rm pre}$, with markers to highlight the $V_{\rm OC}$. Because ionic accumulation can modulate surface recombination, the slope
$\mathrm{d}J/\mathrm{d}V|_{V_{\rm OC}}$ versus $V_{\rm pre}$ transitions between
two plateaus, with the inflection point identifying $V_{\rm IF}$.\cite{hart2024more} However, since this approach relies on ionic modulation of surface recombination, it may not be equally reliable across different device architectures (such as well-passivated devices), and it remains important to determine $V_{\rm IF}$ independently of recombination properties.

% FIGURE 1
% --- %
% --- %

A measurement technique that can probe ionic transport largely independently of recombination properties is transient ion current (TIC), commonly known as bias-assisted charge extraction (BACE).\cite{le2022quantification,jiao2026overcoming} It consists of preconditioning the device at $V_{\rm pre}$, switching the applied voltage (commonly to 0\,V), and measuring the resulting dark current transient due to ion drift.\cite{schmidt2025many} Representative simulated transients are shown in Fig.\,\ref{fig1}b. Because ion drift is proportional to the electric field in the perovskite bulk ($E_{\mathrm{bulk}}$), the ionic conductivity ($\sigma_{\mathrm{ion}}$) can be determined from the initial measured current ($J_{\rm initial}$) as
\begin{equation}
  \sigma_{\mathrm{ion}} = \frac{J_{\rm initial}}{E_{\mathrm{bulk,initial}}},
  \label{eq:sigma_ion}
\end{equation}
where $E_{\mathrm{bulk,initial}}$ is the initial bulk electric field (in PSK) right after the voltage step, before ions redistribute.\cite{diethelm2025probing,alvarez2024ion} For a $V_{\mathrm{pre}} \to 0$\,V switch, if no potential drops across the TLs ($\Delta\phi_{\mathrm{TL}}=0$\,V), then $E_{\mathrm{bulk,initial}} \approx {V_{\mathrm{pre}}} / d_{\mathrm{PSK}}$, where $d_{\mathrm{PSK}}$ is the perovskite thickness over which $V_{\mathrm{pre}}$ drops. As discussed by Diethelm et al.,\cite{diethelm2025probing} when $J_{\rm initial}$ varies linearly with $V_{\mathrm{pre}}$, the slope of the $J_{\rm initial}$--$V_{\mathrm{pre}}$ relation could be used to extract $\sigma_{\mathrm{ion}}$. However, in practice $E_{\mathrm{bulk,initial}}$ may deviate from $V_{\mathrm{pre}}/d_{\mathrm{PSK}}$ due to the effect of the TLs; a significant fraction of $V_{\mathrm{pre}}$ can drop across them as shown in Fig.~\ref{fig1}c, meaning the field that actually sets $J_{\mathrm{initial}}$ is governed instead by the potential drop across the perovskite ($\Delta\phi_{\mathrm{PSK}}$), shown in Fig.~\ref{fig1}d as a function of $V_{\mathrm{pre}}$ (calculated at 0\,V before ions redistribute), for different TL layer thicknesses. In these simulations, both ETL and HTL thicknesses are set to $d_\mathrm{TL}$. Thus in practical PSCs with TLs, Eq.\,\ref{eq:sigma_ion} and its differential form below (based on the slope of $J_{\rm initial}$) yield only an apparent ionic conductivity $\sigma_{\mathrm{app}}$:

\begin{equation}
  \sigma_{\mathrm{app}}(V_{\mathrm{pre}}) = \frac{dJ_{\rm initial}}{dV_{\mathrm{pre}}}\, d_{\mathrm{PSK}}.
  \label{eq:sigma_app}
\end{equation}

$\sigma_{\mathrm{app}}$ may vary with $V_{\mathrm{pre}}$ and differ from the true value ($\sigma_{\mathrm{ion}} = q\,\mu_{\mathrm{ion}}\,N_{\mathrm{ion}}$), particularly when using low permittivity or undoped TLs. This is the case in Fig.\,\ref{fig1}e (for low $V_{\mathrm{pre}}$), where $\sigma_{\mathrm{app}}$ underestimates the true $\sigma_{\mathrm{ion}}$ by an amount that grows with $d_\mathrm{TL}$, reflecting the correspondingly larger $\Delta\phi_\mathrm{TL}$. This implies that extracting the true $\sigma_{\mathrm{ion}}$ from $J_{\mathrm{initial}}$ requires two corrections: accounting for the displacement current density (which opposes the ion drift current), and an electrostatic correction to obtain $\Delta\phi_{\mathrm{PSK}}(V_{\mathrm{pre}})$. Both corrections have been proposed and discussed before,\cite{diethelm2025probing} as we recently analysed in Ref.~\cite{jiao2026overcoming} For the present purpose these corrections can be ignored, since the extraction of $V_{\mathrm{IF}}$ can be performed independently of the true $\sigma_{\mathrm{ion}}$.

% FIGURE 2
% --- %
\begin{figure}[h]
\centering
  \includegraphics[width=\textwidth]{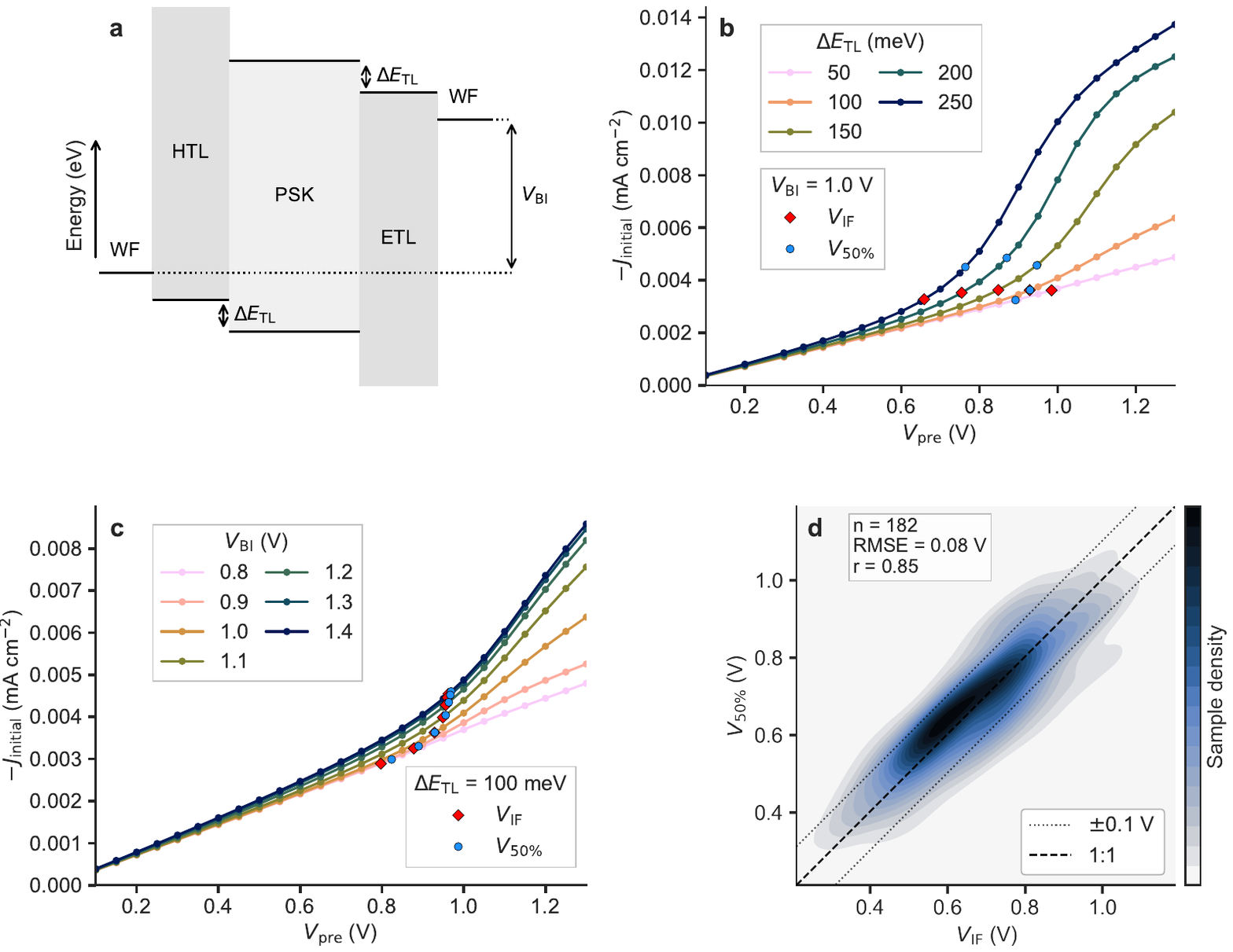}
  \caption{(a) Energy level schematic for a generic PSC, highlighting the TL/PSK energy level offset $\Delta E_{\mathrm{TL}}$ and $V_{\mathrm{BI}}$. (b) Simulated $J_{\rm initial}(V_{\mathrm{pre}})$ from TIC, for different $\Delta E_{\mathrm{TL}}$ with fixed $V_{\mathrm{BI}}$, and (c) for different $V_{\mathrm{BI}}$ with fixed $\Delta E_{\mathrm{TL}}$. $V_{\mathrm{IF}}$ and the $\sigma_{\mathrm{app}}$ half-max $V_{50\%}$ values are shown as red and blue markers, respectively. (d) Results from random parameter sweep simulations (182 samples), showing $V_{50\%}$ versus $V_{\mathrm{IF}}$.}
  \label{fig2}
\end{figure}
% --- %

For ion distributions equilibrated far below $V_\mathrm{IF}$, $\Delta\phi_\mathrm{PSK}$ at 0\,V (thus the initial bulk electric field) scales approximately linearly with $V_\mathrm{pre}$ (dashed line in Fig.\,\ref{fig1}d, shown for the thickest TLs), with a slope ($\sigma_{\mathrm{app}}$) set by the capacitive properties of the stack. This is because ions accumulate at $V_\mathrm{pre}$ limited by the TL capacitances,\cite{jiao2026overcoming} which remain mostly unchanged with voltage in this regime. Above $V_\mathrm{IF}$, the bulk field during preconditioning reverses direction, and the ionic accumulation switches polarity accordingly, enhancing the initial $\Delta\phi_\mathrm{PSK}$. Injected carriers from the metal electrode into the TL pile up at the TL/PSK interface, more strongly when they face an energetic offset (injection barrier) into the perovskite layer.\cite{hart2024more} The accumulation of carriers at the TL/PSK interface raises the capacitive limit for the countercharge of ions on the PSK side. Thus the initial bulk field rises more sharply, as illustrated by the steeper increase of $\Delta\phi_\mathrm{PSK}(V_\mathrm{pre})$ above $V_\mathrm{IF}$. The change of slope happens around $V_\mathrm{IF}$, beyond which the response is no longer linear. Experimentally, $\Delta\phi_\mathrm{PSK}$ can be directly observed through $J_\mathrm{initial}$ (Eq.\,\ref{eq:sigma_ion}-\ref{eq:sigma_app}), as shown by the rise of its derivative $\sigma_\mathrm{app}$ with $V_\mathrm{pre}$ in Fig.\,\ref{fig1}e, where the rising half-maximum of $\sigma_\mathrm{app}$ provides a practical estimate of $V_\mathrm{IF}$, in this case shown as $V_{50\%}$ (where $\sigma_\mathrm{app}$ has reached 50\% of its peak value above the baseline).

Precondition-dependent TIC measurements allow $V_\mathrm{IF}$ to be determined by exploiting the dependence of ionic accumulation on charge accumulation in the TLs. A low geometric TL capacitance ($\propto\varepsilon_\mathrm{TL}/d_\mathrm{TL}$) favours a pronounced slope change in $J_\mathrm{initial}(V_\mathrm{pre})$ at $V_\mathrm{IF}$. For thin TLs, the capacitance is already high such that most of $V_\mathrm{pre}$ already drops across the PSK below $V_\mathrm{IF}$; as a result $\sigma_\mathrm{app}$ becomes closer to the true ionic conductivity ($\sigma_\mathrm{ion}$), and the slope change may become harder to distinguish. In such cases, $V_{50\%}$ becomes less accurate to identify $V_\mathrm{IF}$, as seen in Fig.\,\ref{fig1}e.

To confirm that the change in slope of $J_\mathrm{initial}(V_\mathrm{pre})$ can be used reliably to identify $V_\mathrm{IF}$, Fig.\,\ref{fig2} shows simulated results for additional parameter sweeps. The energy level alignment of a generic PSC is shown in Fig.\,\ref{fig2}a, highlighting the energy level offset at the PSK/TL interfaces ($\Delta E_\mathrm{TL}$) and the $V_\mathrm{BI}$ as the work function (WF) difference between the metal electrodes. The complete parameter set used in simulations is given in Table\,\ref{tab:simparams}. Fig.\,\ref{fig2}b shows the extracted $J_\mathrm{initial}$ from simulated TIC results for varied $\Delta E_\mathrm{TL}$, with a fixed $V_\mathrm{BI}$. In this case only offsets favorable for charge extraction are considered (lower (more negative) energies for electron extraction and higher (less negative) energies for hole extraction relative to the PSK bands). Since the slope change arises from charge accumulation at the TL/PSK interface, it increases with the injection barrier height from the TL into the perovskite layer. The $V_{50\%}$ value is shown to remain relatively close to $V_\mathrm{IF}$, as shown also in Fig.\,\ref{fig2}c for a sweep of $V_\mathrm{BI}$ under fixed $\Delta E_\mathrm{TL}$. For a given $\Delta E_\mathrm{TL}$ (100\,meV at each TL/PSK interface in this case), raising $V_\mathrm{BI}$ via the WF of the electrodes leads to increased charge injection into the TLs, enchancing the slope change around $V_\mathrm{IF}$. To generalize further, 182 simulations were carried out with randomized parameter combinations, including varied energetic alignment, charge transport properties of electrons and holes (varied separately), ionic conductivities and transport models  (i.e. single or two-ion mobile), etc. (details in Table\,\ref{tab:fig2d_randparams}). For the random samples, $V_\mathrm{IF}$ extracted through $V_{50\%}$ remains within 100\,mV of the true value for most cases, validating the extraction approach. As shown in Fig.\,\ref{fig:SI_random_sims_intersection} in the Supporting Information (SI) file, an alternative
approach to quantify $V_\mathrm{IF}$ is to fit two linear segments, one to the baseline low-$V_\mathrm{pre}$ region and one to the rising region above it, and take their intersection $V_\mathrm{pre}$ as the estimate. This simple method yields comparable accuracy, with most samples within 100\,mV of the true $V_\mathrm{IF}$, confirming that both approaches
are suitable to be used in practice.

After confirming in simulations how the change in slope of  $J_\mathrm{initial}(V_\mathrm{pre})$ provides a reliable signature of $V_\mathrm{IF}$ across a broad range of device parameters, TIC measurements were next analyzed for real devices with varied contact properties. The reference devices were inverted p-i-n cells with a layer stack comprised of ITO / 4PADCB / Cs$_{0.05}$\allowbreak (FA$_{0.95}$\allowbreak MA$_{0.05}$)$_{0.95}$\allowbreak Pb(I$_{0.95}$\allowbreak Br$_{0.05}$)$_3$ (1.56\,eV) / C$_{60}$ / BCP / Cu. At the hole-collecting contact, a 4PADCB self-assembled monolayer (SAM) was formed by co-deposition, with 4PADCB added to the perovskite precursor so that it assembled at the buried ITO/perovskite interface during film formation.\cite{zheng2023co} SAMs are widely reported to optimize interfacial band alignment.\cite{yuan2025conjugated,guo2025self} At the electron-collecting contact, C$_{60}$ is used as an electron transport layer (ETL). BCP is deposited on top of the ETL, before the metal electrode, where it serves as a buffer layer and has also been reported to improve the energetic alignment of the contact.\cite{nguyen2025tailor} To assess the impact of the SAM and BCP on the energetic alignment of the device, we compare TIC results for the reference with devices in which the SAM, BCP, or both thin interfacial layers are omitted, giving four contact configurations in total. Full details of the $V_\mathrm{pre}$-dependent TIC measurements are provided in the SI file. The preconditioning time was selected to maximize $J_{\rm initial}$ (100\,ms) while avoiding prolonged biasing, which could alter the device properties (Fig.\,\ref{fig:SI_tic_diagram_prectime}).  Based on the observed TIC timescales this preconditioning duration should be sufficient for complete ion redistribution and field screening. The decrease in $J_{\rm initial}$ under prolonged preconditioning seen in Fig.\,\ref{fig:SI_tic_diagram_prectime} is unexpected from a purely electrostatic picture of ionic accumulation and should be the focus of future studies: the initial field upon switching to 0\,V should in theory saturate at a maximum once the field at $V_{\rm pre}$ is fully screened, pointing to a slower secondary process. Measurements were performed in both forward and reverse sweep directions (Fig.\,\ref{fig:SI_tic_vpre_hyst}), confirming that hysteresis was small and that preconditioning for 100\,ms induced only minor changes in the device.

% FIGURE 3
% --- %
\begin{figure}[ht]
\centering
  \includegraphics[width=\textwidth]{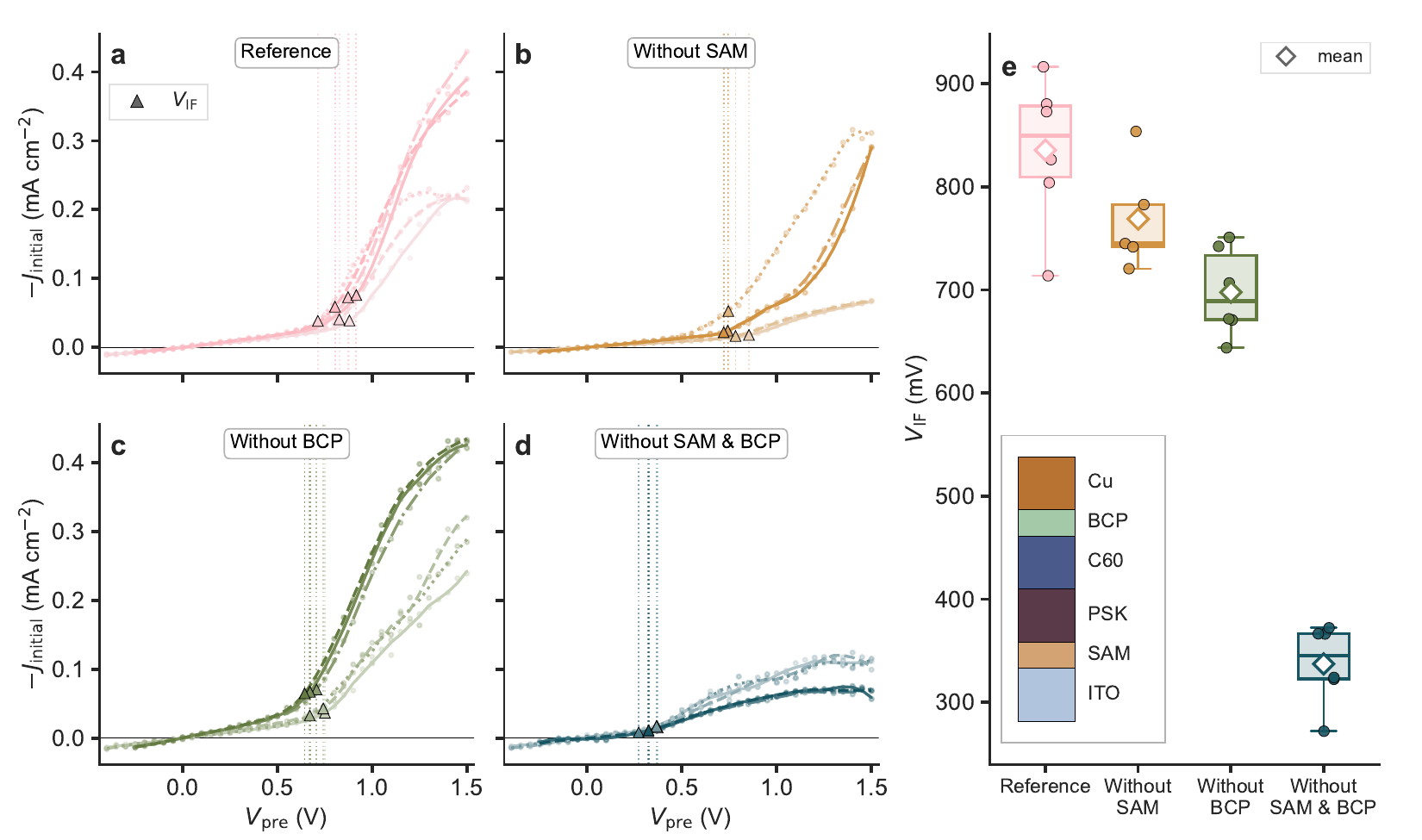}
  \caption{Experimental $J_{\rm initial}(V_{\mathrm{pre}})$ from TIC, for different PSC stacks; (a) reference devices, (b) devices without SAM, (c) without BCP and (d) without both SAM and BCP . (e) $V_{\mathrm{IF}}$ values for all measured devices, extracted from the $\sigma_{\mathrm{app}}$ $V_{50\%}$ as in simulations (Fig.\,\ref{fig:SI_sigma_app}).}
  \label{fig3}
\end{figure}
% --- %

The experimental $J_{\rm initial}(V_{\mathrm{pre}})$ for all devices is shown in Fig.\,\ref{fig3}a-d, where the different lines correspond to different devices of the same condition. In agreement with the simulations, an obvious change of slope can be seen in experiment, indicative of the ionic accumulation polarity switch. The $V_\mathrm{IF}$ values, extracted using the $V_{50\%}$ metric (Fig.\,\ref{fig:SI_sigma_app}), are indicated by the markers and summarized in Fig.\,\ref{fig3}e. The linear intersection $V_\mathrm{pre}$ (Fig.\,\ref{fig:SI_exp_intersection}) yields comparable estimates for $V_\mathrm{IF}$. The reference device provides the highest $V_\mathrm{IF}$. The device without the SAM shows a slight reduction in $V_\mathrm{IF}$, which decreases further for the case without BCP, and drops remarkably when both interfacial layers are omitted, indicating a strongly reduced $V_\mathrm{BI}$. This suggests that the unmodified metal contacts alone provide only a small WF difference, while the interfacial surface modifiers play a key role in establishing more favourable contact energetics to provide a high $V_\mathrm{BI}$. This is in agreement with previous results from Angus et al.\cite{angus2024understanding} discussing how the potential drop in PSK can far exceed the electrode WF difference, since it is set by the Fermi-level positions of the SAM-modified TLs. The small $V_\mathrm{BI}$ provided by the bare metal contacts may also explain why efficient PSCs can be fabricated in both n-i-p and p-i-n architectures with the same electrode ordering on ITO glass substrates. 

\begin{figure}[h]
\centering
  \includegraphics[width=\textwidth]{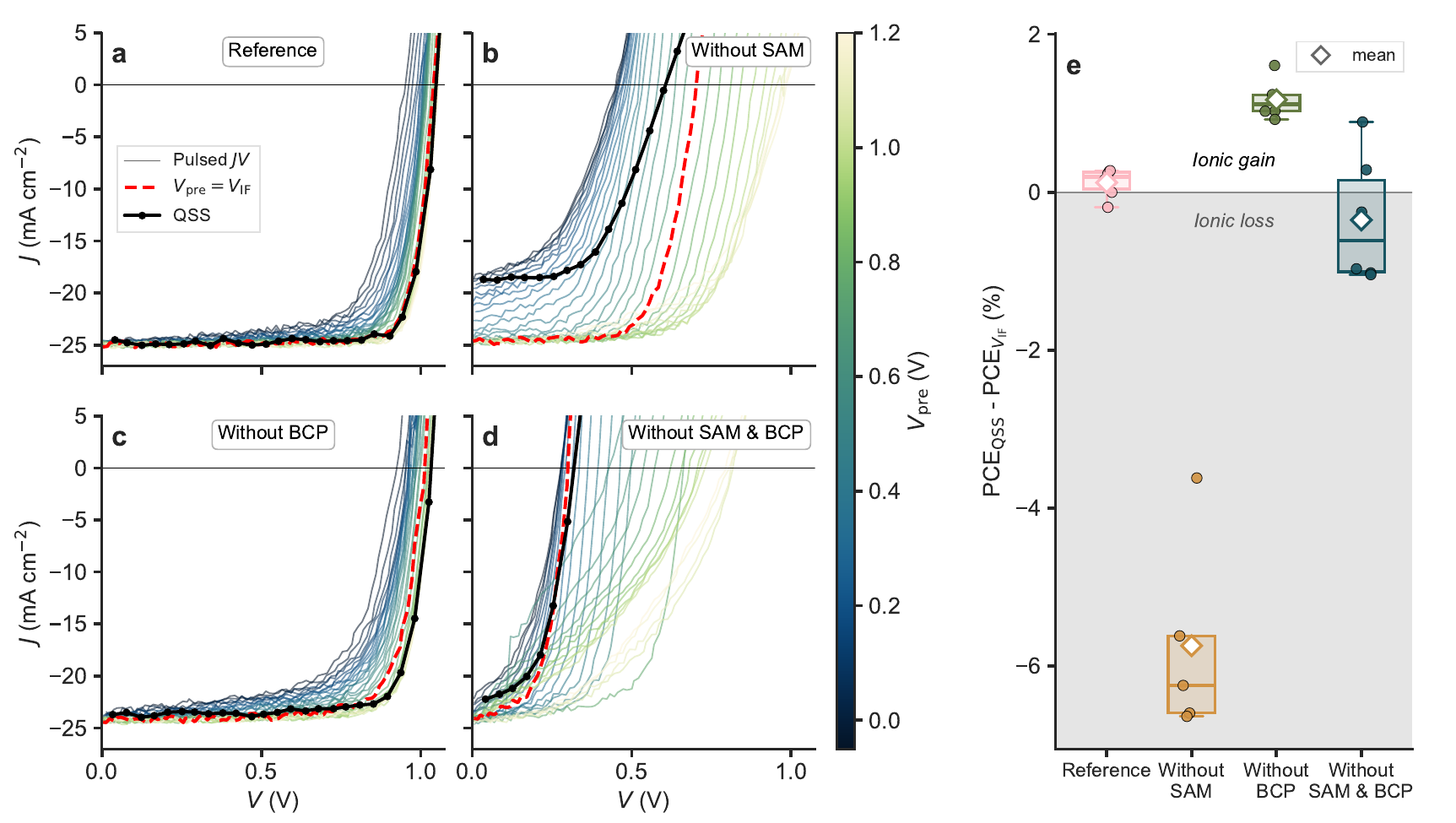}
  \caption{Experimental pulsed $JV$ curves with varied $V_{\mathrm{pre}}$, for different PSC stacks; (a) reference devices, (b) devices without SAM, (c) without BCP and (d) without both SAM and BCP. Red dashed lines correspond to $V_{\mathrm{pre}}=V_{\mathrm{IF}}=V_{50\%}$, selected from TIC results in Fig.\,\ref{fig3}. (e) Quantified ionic PCE difference for all measured devices.}
  \label{fig4}
\end{figure}

The electric-field modulation of the ion distribution and its dependence on the voltage-dependent TL capacitance can be exploited to characterize PSCs via TIC. Since $V_\mathrm{IF}$ is the precondition voltage at which the ion distribution is most uniform, it can now be used for each device, to quantify ionic PCE losses (or gains), relative to the stabilised PCE of the device.\cite{torre2025ionic} Pulsed $JV$ curves measured fast after stabilizing at different $V_\mathrm{pre}$ are shown in Fig.\,\ref{fig4}a-d, for all devices. The measurements were carried out using the approach described by Hill et al.\cite{hill2023ionic}, using a stabilization time of 100\,ms at $V_\mathrm{pre}$ (consistent with the precondition for TIC), after which the current density is measured before switching to different voltages, to provide both the equilibrated quasi-steady-state (QSS) and reconstructed $V_\mathrm{pre}$-dependent $JV$ curves. The effect of ionic accumulation on PCE losses can then be quantified for each device, as the $\mathrm{PCE_{QSS}-PCE_{V_{IF}}}$ (PCE from preconditioned $JV$ at $V_\mathrm{pre}=V_{\mathrm{IF}}$). As shown in Fig.\,\ref{fig4}e, for the reference devices ionic losses are mostly negligible, meaning the presence of mobile ions is not necessarily problematic in this case. However, when the SAM is removed, the QSS PCE drops dramatically, as the bare ITO/PSK contact likely introduces a high rate of surface recombination. The ionic loss in this case becomes considerably high, dominated by a strong short-circuit current density ($J_{\rm SC}$) loss relative to the $V_{\mathrm{IF}}$-precondition. The situation looks different when the SAM is maintained and only the BCP is removed, in this case only a small relative gain in PCE due to ionic accumulation can be observed, dominated by the higher open-circuit voltage ($V_{\rm OC}$) provided by ionic field screening. For the case without both contact modifiers, the PCE becomes extremely low, and similarly poor for both the QSS and $V_{\mathrm{IF}}$-preconditioned $JV$s. In most cases, the effect of ionic accumulation tends to reduce $J_{\rm SC}$ but increase $V_{\rm OC}$. The direction of ion-induced changes in PCE is governed by whether ion-induced current losses or photovoltage gains dominate, which as shown here depends strongly on the contact properties.

% FIGURE 4
% --- %
% --- %

To characterize the role of mobile ions in PSCs, it is important not to overestimate the PCE loss caused by electric-field screening; ions can amplify or mitigate recombination losses and can thus be either detrimental or beneficial, depending on which effect dominates at the maximum power point. In the devices studied here, removing the SAM or the BCP interfacial layer produced opposite trends in the ionic PCE change. Quantifying ionic PCE losses or gains first requires measuring $V_{\mathrm{IF}}$, so that the device can be preconditioned at the ion distribution closest to an equivalent device without ions. As demonstrated here, precondition-dependent TIC measurements can provide $V_{\mathrm{IF}}$ simply and reliably. The analysis also offers a straightforward way to compare contact properties across device modifications independently of recombination, which should also aid future efforts in PSC device design.

\subsection*{Acknowledgements}

This research received funding from the European Union's Horizon 2020 program under grant agreement no. 851676 (ERC StGrt),  Swiss National Science Foundation Grant no. 209553 and SNF Korean-Swiss Science and Technology Programme project number 218518.

\subsection*{Author Contributions}
M.T.C. and S.P.S. contributed equally to this work. M.T.C., M.D. and S.P.S. conceptualized the study. S.P.S. performed all experimental measurements and validated the experimental analysis. M.T.C. performed the simulations, analyzed the experimental and simulation data, and wrote the manuscript with input from S.P.S. H.L. and F.J. fabricated the samples. W.T. supervised the study. All authors discussed the results and approved the final version of the manuscript.

%\printbibliography
%\bibliographystyle{unsrt}
%\bibliography{references}

\newpage
\setcounter{section}{0}
\setcounter{figure}{0}
\setcounter{table}{0}
\setcounter{equation}{0}
\renewcommand{\thesection}{S\arabic{section}}
\renewcommand{\thefigure}{S\arabic{figure}}
\renewcommand{\thetable}{S\arabic{table}}
\renewcommand{\theequation}{S\arabic{equation}}
\renewcommand{\theHsection}{S\arabic{section}}
\renewcommand{\theHfigure}{S\arabic{figure}}
\renewcommand{\theHtable}{S\arabic{table}}
\renewcommand{\theHequation}{S\arabic{equation}}

\section*{Supplementary Information}
\section{Methods}

\subsection{Drift-diffusion simulations}
\begin{table}[h]
    \centering
    \caption{Parameters used for the simplified drift-diffusion simulations of Figure~1, carried out using Setfos 6.0. BOT is the bottom electrode at the electron transport layer side and TOP is the top electrode at the hole transport layer side. For the ion-free reference simulation mobile ions are excluded ($N_a=N_c=0$). The TL thickness is swept from 5 to 50~nm (with $d_\mathrm{ETL}=d_\mathrm{HTL}$) for Figure~1. Figure~2b sweeps the symmetric TL barrier $\Delta E_\mathrm{TL}=\Delta E_\mathrm{HTL}=\Delta E_\mathrm{ETL}$ from 0.05 to 0.25~eV (in steps of 0.05~eV, via paired shifts of the HTL VB and ETL CB relative to the perovskite), with a fixed 30~nm TL thickness. Figure~2c sweeps the built-in voltage $V_\mathrm{BI}=WF_\mathrm{TOP}-WF_\mathrm{BOT}$ from 0.8 to 1.4~V (in steps of 0.1~V, via paired shifts of the top and bottom electrode work functions).}
    \label{tab:simparams}
    \rowcolors{2}{gray!10}{white}
    \begin{tabular}{lccccc}
        \toprule
        Parameter & \textbf{BOT} & \textbf{ETL} & \textbf{PSK} & \textbf{HTL} & \textbf{TOP} \\
        \midrule
        Thickness, $d$ [nm] & & 5--50 (sweep) & 500 & 5--50 (sweep) & \\ \hline
        Work function, WF [eV] & 4.1 & & & & 5.3 \\ \hline
        Valence band energy, VB [eV] & & 7.0 & 5.5 & 5.4 & \\ \hline
        Conduction band energy, CB [eV] & & 4.0 & 3.9 & 2.4 & \\ \hline
        Density of states, $\rm DOS_{VB}$ [cm$^{-3}$] & & $10^{20}$ & $2.2\!\times\!10^{18}$ & $10^{20}$ & \\ \hline
        Density of states, $\rm DOS_{CB}$ [cm$^{-3}$] & & $10^{20}$ & $2.2\!\times\!10^{18}$ & $10^{20}$ & \\ \hline
        Electron mobility, $\mu_n$ [cm$^2$V$^{-1}$s$^{-1}$] & & $10^{-4}$ & 1 & $10^{-4}$ & \\ \hline
        Hole mobility, $\mu_p$ [cm$^2$V$^{-1}$s$^{-1}$] & & $10^{-4}$ & 1 & $10^{-4}$ & \\ \hline
        Anion mobility, $\mu_a$ [cm$^2$V$^{-1}$s$^{-1}$] & & & $4\!\times\!10^{-8}$ & & \\ \hline
        Cation mobility, $\mu_c$ [cm$^2$V$^{-1}$s$^{-1}$] & & & $4\!\times\!10^{-8}$ & & \\ \hline
        Dielectric constant, $\varepsilon$ & & 3 & 22 & 3 & \\ \hline
        Anion density, $N_a$ [cm$^{-3}$] & & & $10^{17}$ & & \\ \hline
        Cation density, $N_c$ [cm$^{-3}$] & & & $10^{17}$ & & \\ \hline
        Bimolecular rec. prefactor, $\beta_\gamma$ [cm$^3$s$^{-1}$] & & & $10^{-11}$ & & \\ \hline
        Bulk SRH lifetimes, $\tau_n$, $\tau_p$ [ns] & & --- & 500 & --- & \\ \hline
        Interface SRH velocity, $v_{\rm int}$ [cm\,s$^{-1}$] & & \multicolumn{3}{c}{100 (at PSK/ETL and PSK/HTL interfaces)} & \\
        \bottomrule
    \end{tabular}
\end{table}

\clearpage

\begin{table}[h]
    \centering
    \caption{Random parameter distributions used to generate the 182 TIC samples in Figure~2d. Each parameter is drawn independently from a uniform (lin) or log-uniform (log) distribution over the given range. Base electrical values not listed here are those of Table~\ref{tab:simparams}. The base perovskite band edges are in this case $CB=4.0$~eV / $VB=5.6$~eV; and the ETL/HTL band offsets and electrode work-function offsets are measured relative to these. Interface SRH velocities $\mathrm{RecVel}_n$ and $\mathrm{RecVel}_p$ at each of the two PSK/CTL interfaces are drawn as four independent samples. Some of the random samples (82) use two mobile ionic species (both anions and cations mobile), while the rest (101) uses only one mobile species (mobile cations only, with anions held static and uniformly distributed at $N_a=N_\mathrm{ion}$).}
    \label{tab:fig2d_randparams}
    \rowcolors{2}{gray!10}{white}
    \begin{tabular}{llcc}
        \toprule
        Parameter & Symbol & Distribution & Range \\
        \midrule
        \multicolumn{4}{l}{\textit{Perovskite (PSK)}} \\
        Thickness                       & $d_\mathrm{PSK}$              & lin   & 300\,--\,900 nm \\ \hline
        Ion density ($N_a\!=\!N_c$)     & $N_\mathrm{ion}$              & log   & $5\!\times\!10^{16}$\,--\,$10^{19}$ cm$^{-3}$ \\ \hline
        Ion mobility ($\mu_a\!=\!\mu_c$)& $\mu_\mathrm{ion}$            & fixed & $10^{-10}$ cm$^{2}$V$^{-1}$s$^{-1}$ or static \\ \hline
        Electron mobility               & $\mu_n$                       & log   & 0.1\,--\,10 cm$^{2}$V$^{-1}$s$^{-1}$ \\ \hline
        Hole mobility                   & $\mu_p$                       & log   & 0.1\,--\,10 cm$^{2}$V$^{-1}$s$^{-1}$ \\ \hline
        Bulk SRH lifetime, electrons    & $\tau_n$                      & log   & 10\,--\,1000 ns \\ \hline
        Bulk SRH lifetime, holes        & $\tau_p$                      & log   & 10\,--\,1000 ns \\ \hline
        \multicolumn{4}{l}{\textit{Electron transport layer (ETL)}} \\
        Thickness                       & $d_\mathrm{ETL}$              & lin   & 1\,--\,200 nm \\ \hline
        Electron mobility               & $\mu_n^\mathrm{ETL}$          & log   & $10^{-5}$\,--\,$10^{-2}$ cm$^{2}$V$^{-1}$s$^{-1}$ \\ \hline
        Donor doping                    & $N_D^\mathrm{ETL}$            & log   & $10^{14}$\,--\,$10^{17}$ cm$^{-3}$ \\ \hline
        LUMO shift below PSK $CB$       & $\Delta E_\mathrm{ETL}$       & lin   & 0\,--\,0.35 eV \\ \hline
        Dielectric constant             & $\varepsilon_\mathrm{ETL}$    & lin   & 3\,--\,20 \\ \hline
        \multicolumn{4}{l}{\textit{Hole transport layer (HTL)}} \\
        Thickness                       & $d_\mathrm{HTL}$              & lin   & 1\,--\,200 nm \\ \hline
        Hole mobility                   & $\mu_p^\mathrm{HTL}$          & log   & $10^{-5}$\,--\,$10^{-2}$ cm$^{2}$V$^{-1}$s$^{-1}$ \\ \hline
        Acceptor doping                 & $N_A^\mathrm{HTL}$            & log   & $10^{14}$\,--\,$10^{17}$ cm$^{-3}$ \\ \hline
        HOMO shift above PSK $VB$       & $\Delta E_\mathrm{HTL}$       & lin   & 0\,--\,0.35 eV \\ \hline
        Dielectric constant             & $\varepsilon_\mathrm{HTL}$    & lin   & 3\,--\,20 \\ \hline
        \multicolumn{4}{l}{\textit{Interfaces (SRH)}} \\
        ETL/PSK velocity ($n$ and $p$)  & $v^\mathrm{ETL/PSK}_{n,p}$    & log   & 1\,--\,1000 cm\,s$^{-1}$ (each) \\ \hline
        PSK/HTL velocity ($n$ and $p$)  & $v^\mathrm{PSK/HTL}_{n,p}$    & log   & 1\,--\,1000 cm\,s$^{-1}$ (each) \\ \hline
        \multicolumn{4}{l}{\textit{Electrodes}} \\
        BOT (ETL) WF offset (deeper)    & $\Delta WF_\mathrm{BOT}$      & lin   & 0\,--\,0.3 eV \\ \hline
        TOP (HTL) WF offset (shallower) & $\Delta WF_\mathrm{TOP}$      & lin   & 0\,--\,0.3 eV \\
        \bottomrule
    \end{tabular}
\end{table}

\clearpage

\subsection{Fabrication}
Patterned indium tin oxide (ITO)-coated glass substrates were sequentially cleaned by ultrasonication in detergent, deionized water, and isopropanol, dried under compressed air flow and treated with UV–ozone for 40~min. The 1.56~eV perovskite precursor solution (1.5~M) with a nominal composition of $\text{Cs}_{0.05}(\text{FA}_{0.95}\text{MA}_{0.05})_{0.95}\text{Pb}(\text{I}_{0.95}\text{Br}_{0.05})_3$ was prepared by dissolving FAI, CsI, MABr, $\text{PbI}_{2}$, $\text{PbBr}_2$ and $\text{PbCl}_2$ in DMF/DMSO (4:1, v/v), with 5 mol\% excess PbI2, 1 mol\% PbCl2 and 25 mol\% MACl as additives. The solution was shaken at 45$^\circ C$ until fully dissolved and filtered through a 0.22 $\mu$m hydrophobic PTFE filter before use. 

For the reference devices, the 4PADCB self-assembled monolayer (SAM) was co-deposited with the perovskite: 30$\mu$L of $8 \text{mg}/\text{mL}$ 4PADCB stock solution in DMF/DMSO (4:1, v/v) was added to 400$\mu$L of the filtered perovskite solution, so that 4PADCB assembles at the buried ITO/perovskite interface during film formation. For devices without SAM, the pristine perovskite solution (without 4PADCB) was deposited directly on the UV–ozone-treated ITO. 

The perovskite films were deposited in a N2-filled glovebox. 80~$\mu$L of the precursor solution was spin-coated using a two-step program of 2500~rpm for 10~s and 5000~rpm for 40~s, with 280~$\mu$L chlorobenzene dropped onto the centre of the substrate 20~s after the start of spin-coating (i.e. 10~s into the second step). The films were then annealed at 100$^\circ C$ for 30~min. C60 (25~nm, 0.1 $\rm \AA~s^{-1}$), bathocuproine (BCP; 5 nm, 0.1 $\rm \AA~s^{-1}$) and Cu (165 nm, 0.1–2 $\rm \AA~s^{-1}$) were subsequently deposited by thermal evaporation, with the Cu electrodes evaporated through a shadow mask defining an active area of $\approx$ 0.1 $\rm cm^2$. For devices without BCP, the corresponding substrates were shielded by a mechanical substrate shutter during the BCP deposition, so that all devices shared the same C60 and Cu evaporation runs. All four device types were fabricated in the same batch, with two substrates per condition. 

\subsection{TIC}
Transient ion current (TIC) measurements were acquired using a Keithley 2636B SourceMeter, interfaced via Test Script Processor (TSP) and automated using custom Python scripts. For each measurement, a $100 \text{ ms}$ preconditioning pulse ($V_{\text{pre}}$) was applied before sampling the transient current at $0\text{ V}$ for $2\text{ s}$ with a $50\ \mu\text{s}$ ($0.05\text{ ms}$) temporal resolution. The preconditioning time ($t_\text{pre}$) of $100 \text{ ms}$ was determined by evaluating the effect of varying $t_{\text{pre}}$ across six orders of magnitude ($0.1\text{ ms}$ to $100\text{ s}$), selecting the value that provided the maximum $J_\text{initial}$, as shown in Fig.~\ref{fig:SI_tic_diagram_prectime}.

The maximum of $J_\text{initial}$ after $100\text{ ms}$ preconditioning indicates that this time is enough for fast ions (those which should dominate hysteresis) to equilibrate at $V_{\text{pre}}$, since the electric field after switching (thus $J_\text{initial}$) should be maximized when ions have fully equilibrated during the precondition. The decrease of $J_\text{initial}$ seen at longer $t_\text{pre}$ is indicative of an unknown secondary process which can reduce the initial electric field, and should be the focus of future studies.

To exclude hysteresis effects, the precondition voltage ($V_{\text{pre}}$) was swept from $-0.4\text{ V}$ to $1.5\text{ V}$ across both sweep directions, executing the reverse scan prior to the forward scan (Fig.~\ref{fig:SI_tic_vpre_hyst}). Due to the fast transient nature of the TIC response, optimal current autoranging was predetermined to prevent clipping or measurement delays. Current ranges were probed at the maximum preconditioning bias ($V_{\text{pre}} = 1.5\text{ V}$) for $100\text{ ms}$, initiating from $1\ \mu\text{A}$. To eliminate potential history effects or electrical stress induced during autoranging, a $100\text{ s}$ relaxation period at short-circuit ($0\text{ V}$) was applied prior to data acquisition. Furthermore, a $10\text{ s}$ rest interval at $0\text{ V}$ was used between consecutive $V_{\text{pre}}$ steps. Due to the high acquisition speed of the SMU relative to power line interference, data were prone to line frequency noise, and therefore, $40\text{--}60\text{ Hz}$ line noise and its higher harmonics were removed prior to analysis using a Fast Fourier Transform (FFT) filter combined with a centered rolling average window ($5\text{--}13\text{ points}$).

\begin{figure}[H]
    \centering
    \includegraphics[width=\linewidth]{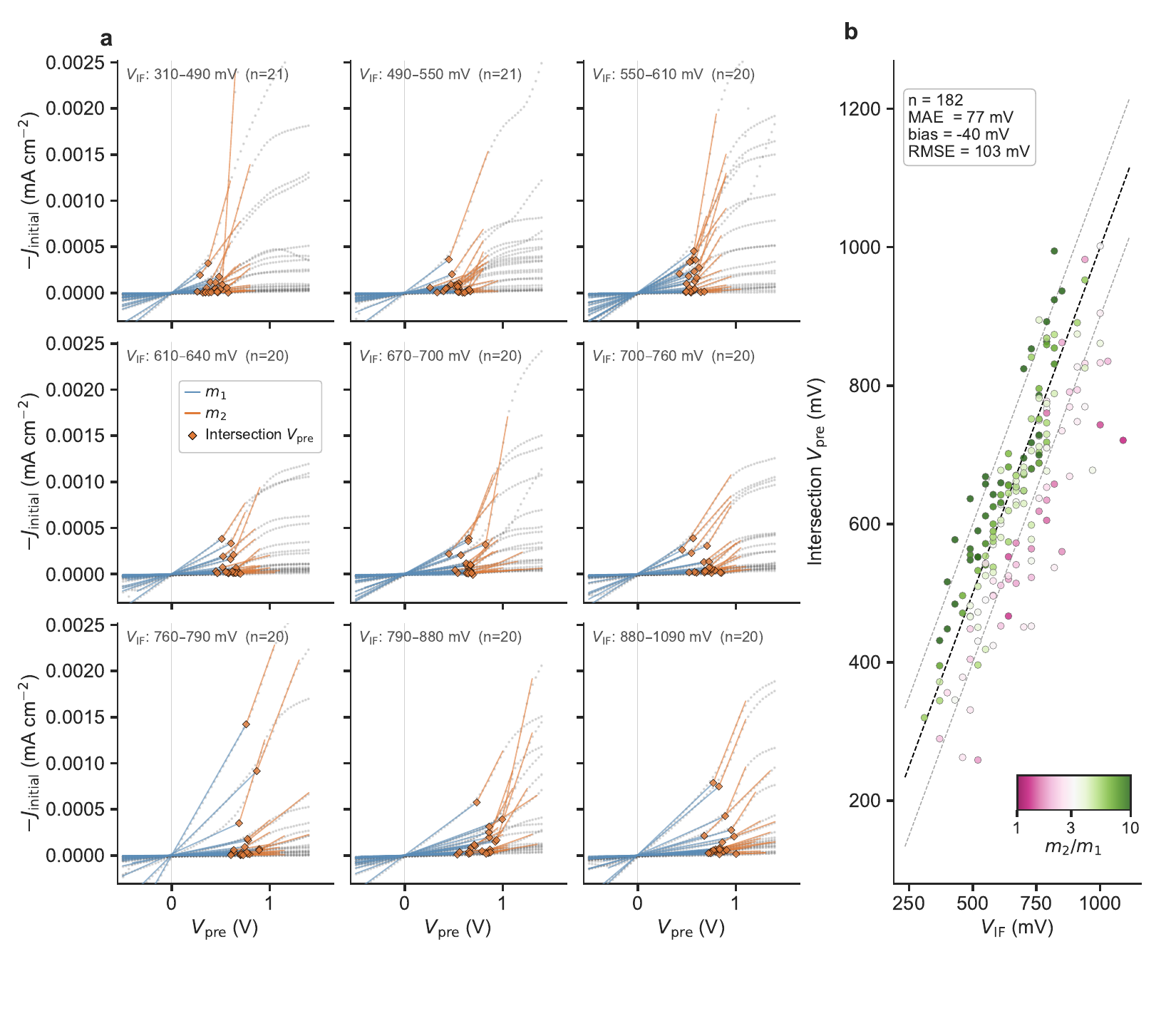}
    \caption{Validation of a linear intersection method for extracting $V_\mathrm{IF}$ from $-J_\mathrm{initial}(V_\mathrm{pre})$, applied to 182 random-parameter TIC simulations. (a) Representative $-J_\mathrm{initial}(V_\mathrm{pre})$ curves sorted into nine bins of increasing $V_\mathrm{IF}$. For each sample, two linear fits with gradients $m_1$ (flat low-voltage segment, blue) and $m_2$ (steep rising segment, orange) are applied; their intersection gives an estimate $V_\mathrm{pre}$ (diamond markers) corresponding to the loss of linearity above $V_\mathrm{IF}$. (b) Intersection $V_\mathrm{pre}$ vs true $V_\mathrm{IF}$, colour-coded by the slope ratio $m_2/m_1$, showing how the analysis becomes inaccurate when the ratio approaches 1 (no change of slope). The black dashed line indicates the 1:1 reference and the grey dashed lines $\pm100$\,mV bands.}
    \label{fig:SI_random_sims_intersection}
\end{figure}

\begin{figure}[H]
    \centering
    \includegraphics[width=\linewidth]{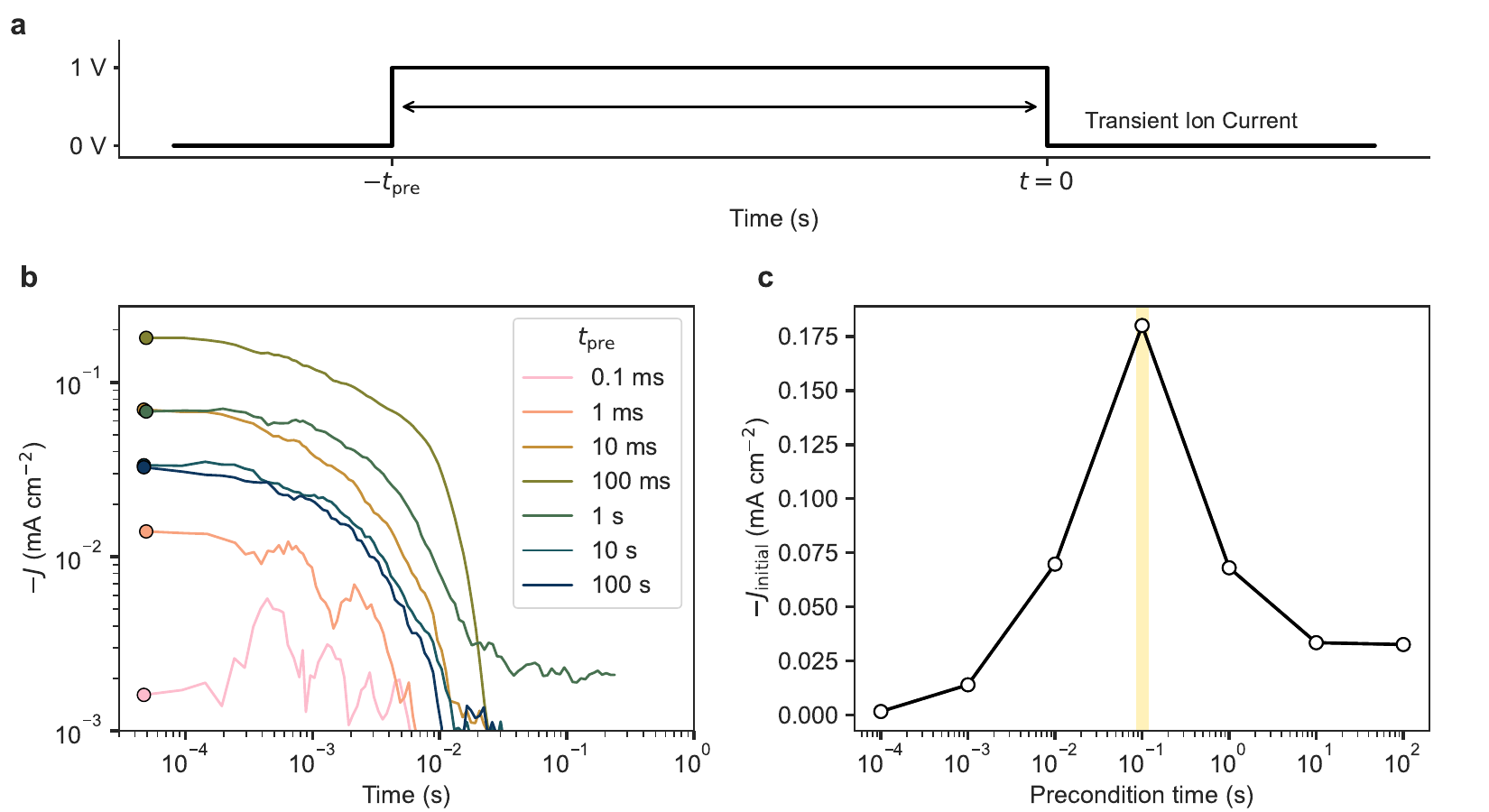}
    \caption{(a) Schematic of preconditioning voltage step used for TIC, highlighting the precondition time $t_\text{pre}$. (b) TIC after 1\,V preconditioning for varied $t_\text{pre}$, measured for a reference device stack. (c) $J_\text{initial}$ from markers in (b), plotted versus $t_\text{pre}$.}
    \label{fig:SI_tic_diagram_prectime}
\end{figure}

\begin{figure}[H]
    \centering
    \includegraphics[width=1\linewidth]{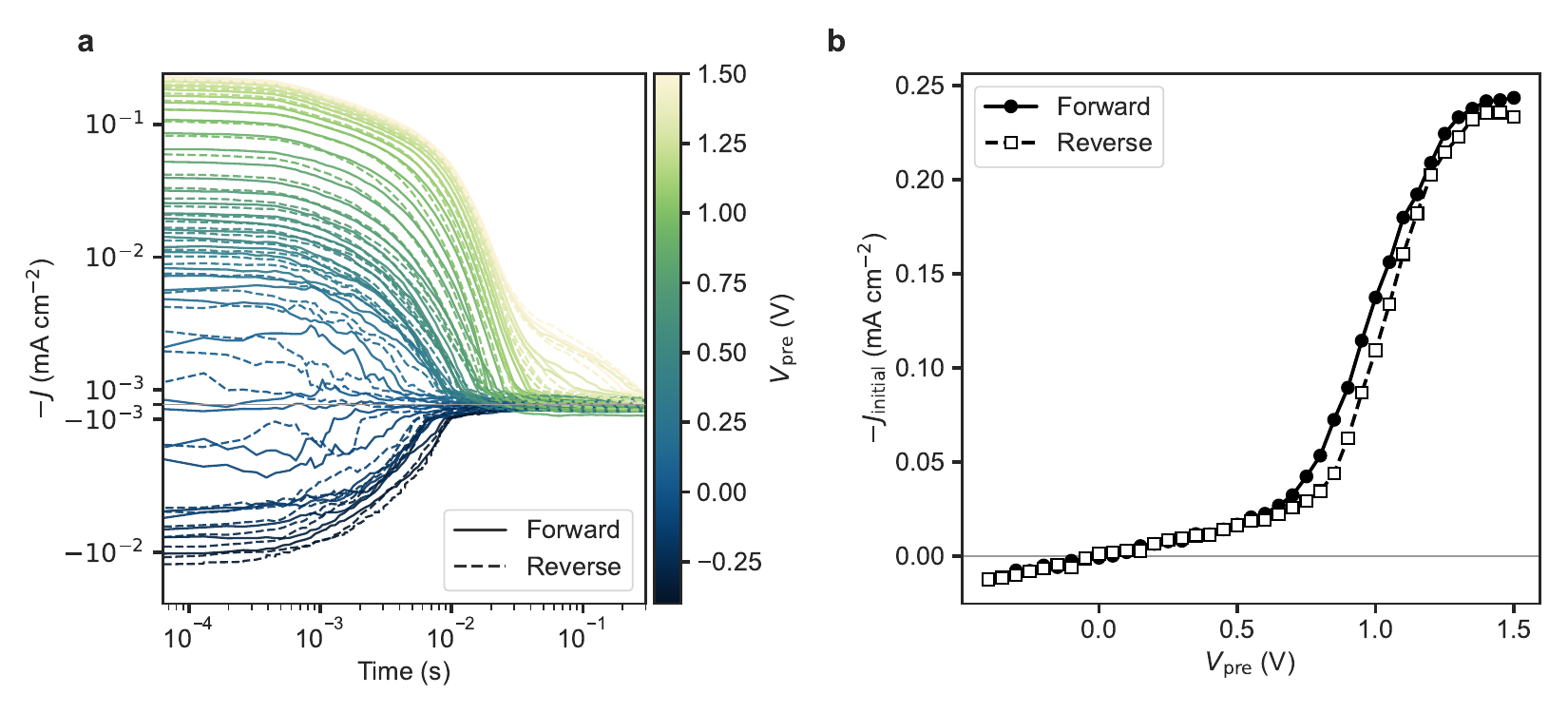}
    \caption{(a) TIC measured for different $V_\text{pre}$, first on a forward scan from negative to positive voltages, and subsequently in reverse. (b) Hysteresis of $J_\text{initial}$.}
    \label{fig:SI_tic_vpre_hyst}
\end{figure}

\begin{figure}[H]
    \centering
    \includegraphics[width=1\linewidth]{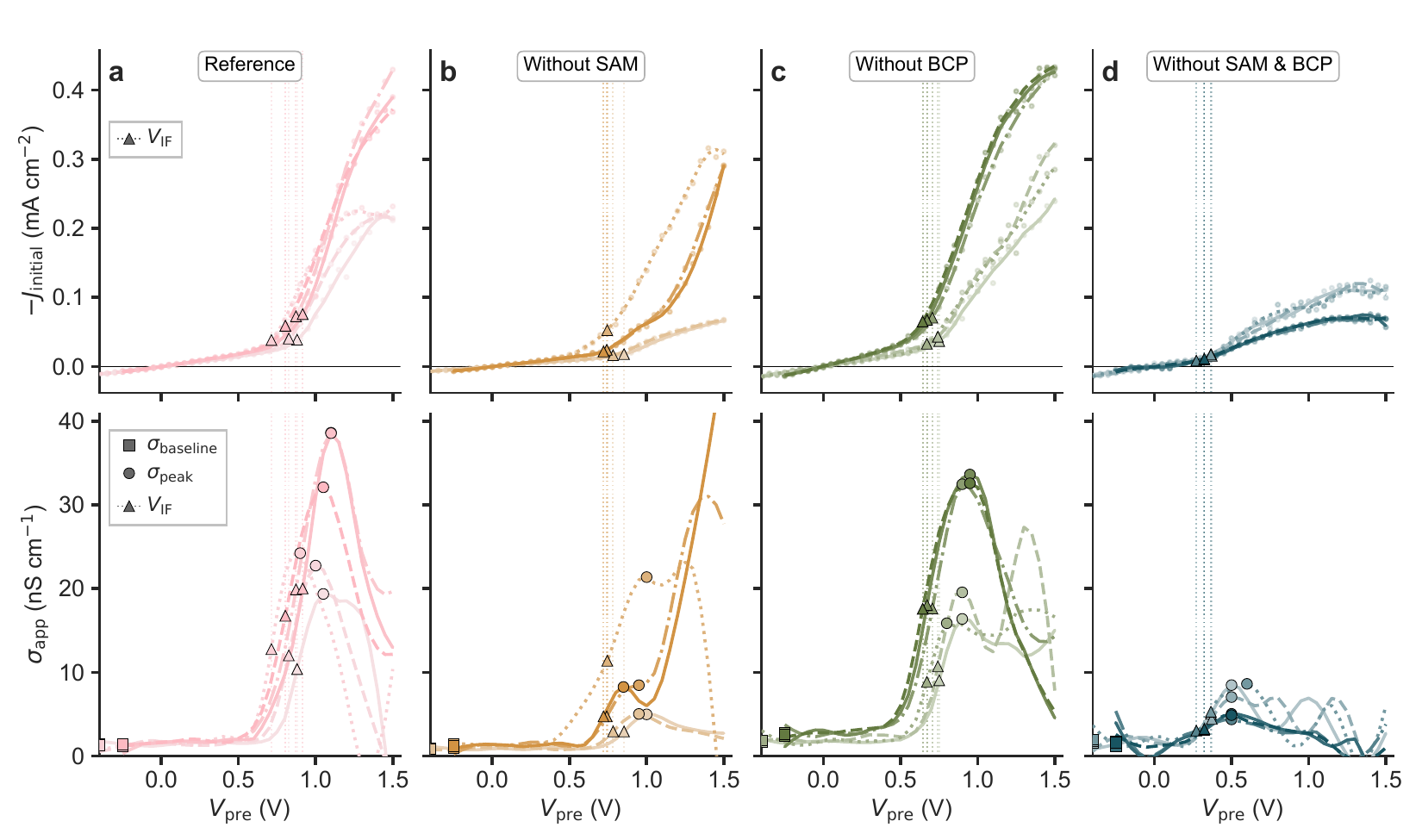}
    \caption{Experimental $-J_\mathrm{initial}(V_\mathrm{pre})$ (top) and apparent ionic conductivity $\sigma_\mathrm{app}(V_\mathrm{pre})$ (bottom) from TIC measurements, for different PSC stacks; (a) reference devices, (b) devices without SAM, (c) without BCP and (d) without both SAM and BCP. Square markers indicate $\sigma_\mathrm{baseline}$, round markers $\sigma_\mathrm{peak}$ (first observed peak) and triangles $V_\mathrm{IF}$ as $V_{50\%}$, i.e. the half-maximum of the $\sigma_\mathrm{app}$ peak above its baseline value at low $V_\mathrm{pre}$.}
    \label{fig:SI_sigma_app}
\end{figure}

\begin{figure}[H]
    \centering
    \includegraphics[width=1\linewidth]{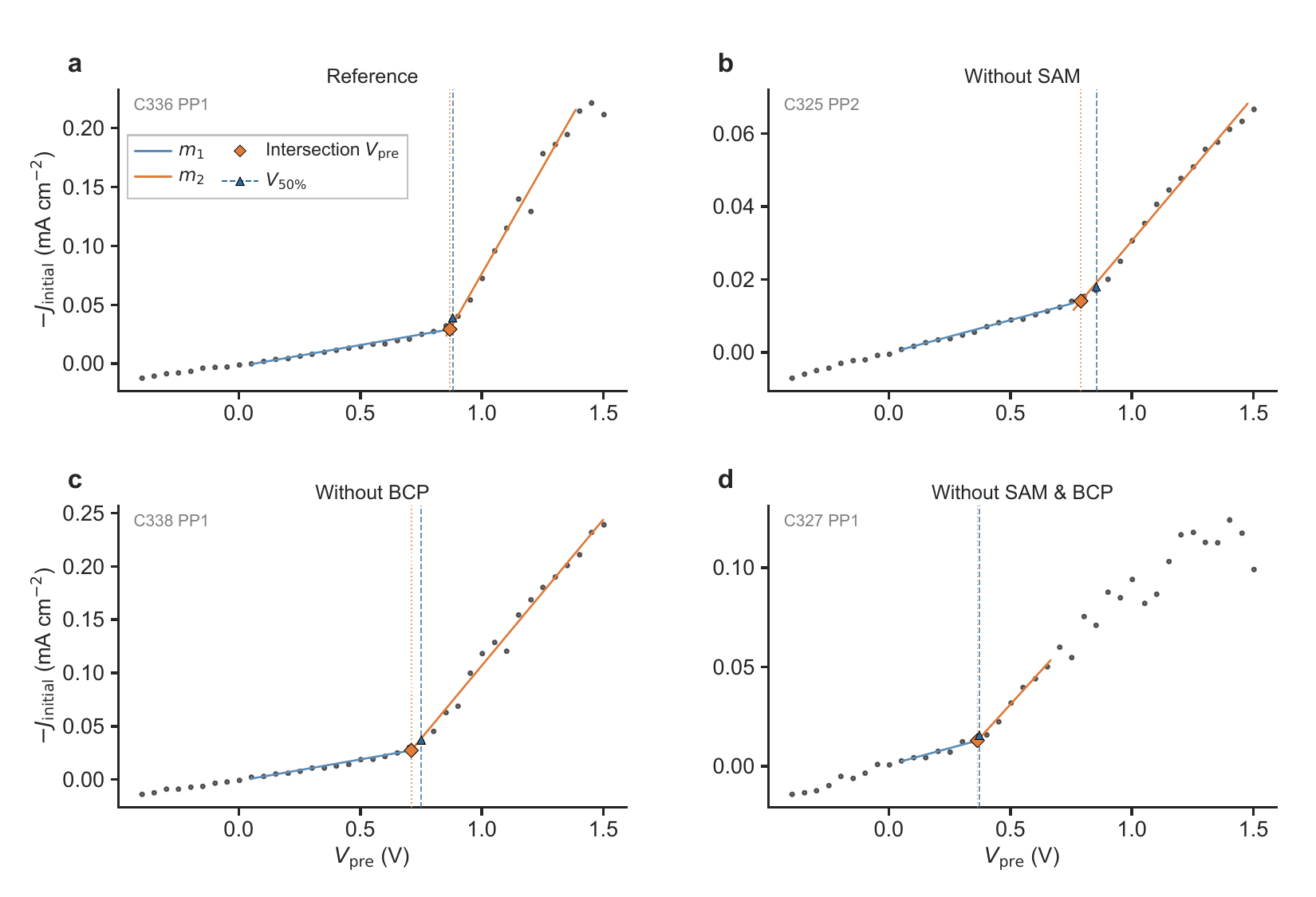}
    \caption{Linear intersection method applied to experimental $-J_\mathrm{initial}(V_\mathrm{pre})$ from TIC measurements, for different PSC stacks; (a) reference devices, (b) devices without SAM, (c) without BCP and (d) without both SAM and BCP. For each device, two linear fits with gradients $m_1$ (flat low-voltage segment, blue) and $m_2$ (steep rising segment, orange) are applied; their intersection $V_\mathrm{pre}$ (diamond markers) marks the onset of deviation from the $m_1$ linear trend. Triangle blue markers indicate $V_\mathrm{IF}$ estimated as $V_{50\%}$, i.e.\ the half-maximum of the $\sigma_\mathrm{app}$ peak above its baseline value at low $V_\mathrm{pre}$, showing a good agreement.
}
    \label{fig:SI_exp_intersection}
\end{figure}

\subsection{Pulsed JV curves}
Stabilise and pulse $J\text{--}V$ (SaP $J\text{--}V$) measurements were conducted under $1\text{-sun}$ AM1.5G illumination using a Keithley 2636B SMU controlled via Python and TSP. The solar simulator (Class ABB LCS-100, Oriel) was calibrated using a certified silicon reference diode (RS-ID-2, Fraunhofer ISE). To maintain consistency with transient current parameters, $V_{\text{pre}}$ was swept from $-0.05\text{ V}$ to $1.2\text{ V}$ with a $100\text{ ms}$ dwell time ($t_{\text{pre}}$) to record the quasi-steady-state (QSS) curve before pulsing. Subsequently, pulsed sweeps ($5\text{ ms}$ pulse width, $50\text{ ms}$ period) were applied across the same potential span to reconstruct $J\text{--}V$ curves for varied $V_{\text{pre}}$.

\end{document}